\documentclass[twocolumn,amsmath,times]{aastex702}
\usepackage{booktabs}

\makeatletter
\renewcommand{\email@error}[1]{\PackageWarningNoLine{thesan_apjl}{Missing author email for #1}}
\makeatother

\newcommand{\xhi}{x_{\mathrm{HI}}}
\newcommand{\mpc}{h^{-1}\,\mathrm{cMpc}}
\newcommand{\thesan}{\textsc{thesan-1}}
\newcommand{\torrch}{\textsc{torrch}}

\shorttitle{Mapping reionization across simulations}
\shortauthors{Maitra et al.}

\begin{document}

\title{Cross-Simulation Generalisation of Galaxy-Based Reconstruction of the Patchy Distribution of Neutral Hydrogen during Reionization}

\author{Soumak Maitra}
\email[show]{soumak.maitra@theory.tifr.res.in}
\affiliation{Tata Institute of Fundamental Research, Homi Bhabha Road, Mumbai 400005, India}

\author{Girish Kulkarni}
% Add the author-confirmed \email{...} here before submission.
\affiliation{Tata Institute of Fundamental Research, Homi Bhabha Road, Mumbai 400005, India}

\author{Vipul Arora}
% Add the author-confirmed \email{...} here before submission.
\affiliation{Department of Electrical Engineering (ESAT), KU Leuven, 3001 Leuven, Belgium}

\author{Matteo Viel}
% Add the author-confirmed \email{...} here before submission.
\affiliation{Istituto Nazionale di Astrofisica -- Osservatorio Astronomico di Trieste, Via Tiepolo 11, Trieste, Italy}
\affiliation{SISSA International School for Advanced Studies, Via Bonomea 265, 34136, Trieste, Italy}
\affiliation{INFN - Sezione di Trieste, via Valerio 2, 34127, Trieste, Italy}
\affiliation{IFPU, Institute for Fundamental Physics of the Universe, Via Beirut 2, 34014 Trieste, Italy}
\affiliation{ICSC - Centro Nazionale di Ricerca in High Performance Computing, Big Data e Quantum Computing,\protect\linebreak{} Via Magnanelli 2, Bologna, Italy}

\author{James S. Bolton}
% Add the author-confirmed \email{...} here before submission.
\affiliation{School of Physics and Astronomy, University of Nottingham, University Park, Nottingham, NG7 2RD, UK}

\author{Martin G. Haehnelt}
% Add the author-confirmed \email{...} here before submission.
\affiliation{Kavli Institute for Cosmology and Institute of Astronomy, Madingley Road, Cambridge, CB3 0HA, UK}

\author{Laura Keating}
% Add the author-confirmed \email{...} here before submission.
\affiliation{Institute for Astronomy, University of Edinburgh, Blackford Hill, Edinburgh, EH9 3HJ, UK}

\correspondingauthor{Soumak Maitra}
\date{8 December 2026}

\begin{abstract}
The recent demonstration that a three-dimensional U-Net, TORRCH, can reconstruct the patchy ionization field from mock galaxy surveys opens the prospect of observational reionization tomography, moving beyond constraints on the mean neutral hydrogen fraction. Crucial to this prospect, however, is the ability of such models to generalize across different astrophysical prescriptions. We test the cross-simulation generalization of TORRCH, trained on Sherwood--Relics, by applying it to the independent radiation-hydrodynamical simulation THESAN-1 at $z\simeq7$, without retraining or recalibration. Despite substantial differences in gas dynamics, galaxy formation, ionizing sources, radiative feedback and Ly$\alpha$ emission modelling, joint reconstructions from Ly$\alpha$ emitters (LAEs) and UV-selected galaxies achieve Pearson correlations with the true neutral hydrogen fraction field of 0.78 and 0.70 for deep and shallow samples, respectively, rising to 0.92 and 0.87 after Gaussian smoothing on $5\,\mpc$ scales. These are comparable to the corresponding Sherwood--Relics values (0.95 and 0.85), while the shallow joint reconstruction outperforms its LAE-only counterpart (0.76). Both joint reconstructions broadly reproduce the power spectrum and the PDF of the neutral fraction. These results suggest a remarkable robustness of the spatial relationship between observable galaxy populations and the ionization field, strengthening prospects for reionization tomography with Subaru, JWST and Roman ahead of direct 21-cm imaging.\end{abstract}

% Original subject keywords for reference when selecting submission UAT terms.
% methods: numerical -- galaxies: high-redshift -- intergalactic medium -- dark ages, reionization, first stars

\section{Introduction}

Mapping the reionization of cosmic hydrogen in three dimensions has long been a goal of observational cosmology.
The Thomson optical depth to the cosmic microwave background (CMB), absorption in quasar spectra and the evolving visibility of Ly$\alpha$ emission constrain how the volume-averaged neutral hydrogen fraction, $\langle\xhi\rangle(z)$, evolves \citep[e.g.][]{davies2018,mason2018,planck2018cp,Bosman2022}.
The sizes and spatial distribution of ionized regions provide complementary constraints on the sources of ionizing radiation and on how far it travels through the intergalactic medium (IGM).
At fixed $\langle\xhi\rangle$, rare, strongly clustered sources tend to produce larger ionized regions than more abundant faint galaxies, while dense neutral absorbers can limit their growth \citep{furlanetto2004,mcquinn2007}.
Reionization morphology also affects the angular power spectrum of the patchy kinetic Sunyaev--Zel'dovich (kSZ) signal, making it harder to infer the duration of reionization from this signal \citep{Gorce2020ksz,Chen2023ksz}.

Tomography of the redshifted 21-cm line directly probes reionization morphology, although resolving individual structures requires high sensitivity and effective foreground removal \citep{Mellema2015,LiuShaw2020}.
High-redshift galaxies offer a complementary probe.
Because Ly$\alpha$ transmission depends on the extent of ionized gas along the sightline, the spatial distribution of Ly$\alpha$ emitters (LAEs) carries information about the underlying ionization morphology \citep{Mcquinn2007b,Mesinger2008lae,Neyer2026}.
Spatial variations in LAE abundance relative to continuum-selected galaxies \citep{Yoshioka2022}, together with spectroscopy of neighbouring galaxies, have motivated methods to locate ionized regions and estimate their sizes \citep{cooper2024,Lu2025,Nikolic2025}.

Neural networks trained on simulations can use the spatial distribution of galaxies to reconstruct reionization morphology.
\citet{Yoshiura2021} used generative adversarial networks to reconstruct projected 21-cm brightness-temperature maps from LAE distributions.
\citet[][hereafter Paper~I]{TORRCH} developed \torrch\ (Tomographic Reconstruction of the Reionization of Cosmic Hydrogen) to reconstruct the continuous three-dimensional neutral hydrogen fraction field, $\xhi(\boldsymbol{r})$.
Its convolutional neural networks learn from mock galaxy catalogues and ionization fields, using the positions and luminosities of LAEs and ultraviolet (UV) continuum-selected galaxies (non-Ly$\alpha$-selected galaxies, or NLSGs) across a range of scales without assuming a particular geometry for ionized regions.

Before applying such methods to observations, we need to establish how sensitive their reconstructions are to the physical and numerical choices made in the training simulations.
Validation within a single simulation framework can only partly address this question.
Neural networks trained to infer reionization parameters from 21-cm maps have shown substantial declines in performance when applied to a different semi-numerical model \citep{ZhouLaPlante2022,Sooknunan2024}, although training on multiple simulation frameworks can reduce this sensitivity \citep{Solt2026}.
Similar limitations arise when using individual galaxy properties for cosmological inference across hydrodynamical simulations \citep{EcheverriRojas2023}.
Other applications have generalised successfully across simulations, including cosmological inference from galaxy positions and velocities \citep{deSanti2023} and segmentation of ionized regions in 21-cm maps \citep{Bianco2021}.

In galaxy-based reionization tomography, modelling choices affect both the neutral hydrogen field and the galaxies used to trace it.
Galaxy formation, ionizing emissivity and radiative feedback shape the distribution of neutral hydrogen, while intrinsic Ly$\alpha$ emission and emergent line profiles determine how the surrounding ionization structure affects observed Ly$\alpha$ luminosities \citep{HutterLAE2023}.
For example, a larger redward velocity offset of the Ly$\alpha$ line can compensate for a shorter distance to neutral gas along the sightline \citep{MasonGronke2020}.
The inferred association between LAEs and ionized regions therefore depends on how Ly$\alpha$ emission is modelled.
\citet{Yoshiura2021} recovered large-scale correlations across semi-numerical and radiative transfer models that shared the same density field, halo catalogue and intrinsic Ly$\alpha$ emission prescription.
How well galaxy-based tomography generalises when these ingredients vary together remains an open question.

In this Letter, we test this by applying \torrch\ networks trained exclusively on Sherwood--Relics to \thesan\ \citep{Kannan2022,GaraldiTHESAN2024}, an independent radiation-magnetohydrodynamical simulation, without retraining or recalibration.
The two simulations use independent density realisations and differ in their treatment of gas dynamics, galaxy formation, ionizing sources, radiative feedback and Ly$\alpha$ emission and transmission (Section~\ref{sec:models}).

\section{From Sherwood--Relics to THESAN}
\label{sec:models}

\subsection{Physical modelling of reionization and its tracers}

Sherwood--Relics and \thesan\ use independent realisations of the cosmological density field and model both reionization and its observable galaxy tracers differently. Table~\ref{tab:models} summarises the main differences between the training and test simulations.

\begin{table*}[htbp]
\centering
\caption{Physical and numerical differences between the training (Sherwood--Relics + \textsc{aton-he}) and test (\thesan) simulations. Box lengths are comoving. Both simulations use the M1 closure for the moment equations of ionizing radiation.}
\label{tab:models}
\begin{tabular*}{.92\linewidth}{@{\extracolsep{\fill}}lll@{}}
\toprule
 & Sherwood--Relics + \textsc{aton-he} & \thesan\\
\midrule
Redshift & 7.14 & 7.02\\
Box length & $236$ cMpc & $95.5$ cMpc\\
Gas dynamics & SPH (\textsc{p-gadget3}) & Moving mesh (\textsc{arepo})\\
Ionizing transfer & Post-processed & Coupled to the gas\\
Ionizing emissivity & Halo mass-based & Stellar population-based\\
UV luminosity & Abundance matching & Stellar synthesis, dust\\
Intrinsic Ly$\alpha$ & Empirical EW & Recombination and\\
 & distribution & collisional excitation\\
Emergent line & Redshifted Gaussian & Asymmetric double peak\\
\bottomrule
\end{tabular*}
\end{table*}

Our training simulations use the 160 \(h^{-1}\) cMpc Sherwood–Relics smoothed-particle hydrodynamical simulation \citep{bolton17,puchwein2023}. Ionizing radiative transfer is computed in post-processing with \textsc{aton-he}, with ionizing emissivities proportional to halo mass \citep{asthana2024}. For brevity, we refer to these \textsc{aton-he} reionization models as Sherwood–Relics throughout this Letter. The Fiducial, Early and Extremely Early reionization histories used to train the networks in Paper~I share the same density realisation and galaxy assignment prescription. At $z=7.14$, Paper~I uses six octants of each model for training, a seventh for validation and the eighth as a benchmark within the suite. Paper~I also tests an Oligarchic model withheld from training and validation.

\thesan\ evolves the gas and ionizing radiation together on a moving mesh with \textsc{arepo-rt}, starting with $2100^3$ gas cells and an equal number of dark matter particles \citep{KannanAREPORT2019,Kannan2022}. Star formation, chemical enrichment and feedback follow the IllustrisTNG model. The simulation uses \textsc{bpass} spectra to compute ionizing luminosities from stellar ages and metallicities, with a birth-cloud escape fraction of 0.37 \citep{GaraldiTHESAN2024,GaraldiTHESANCorrection2026}. Haloes of the same mass can therefore have different ionizing emissivities. Coupling radiation to the gas also allows photoheating to change the gas distribution as ionization fronts propagate.

In Sherwood--Relics, \textsc{SiMPLE-Gen} assigns UV magnitudes by abundance matching and sets the duty cycle using halo growth over 50 Myr. At fixed UV magnitude, it draws Ly$\alpha$ equivalent widths (EWs) from an empirical distribution \citep{weinberger2019,Maitra2025}. To obtain the observed Ly$\alpha$ luminosity, we multiply the line profile by the transmission through circumgalactic and intergalactic gas and integrate over the line. The profile is Gaussian, with a dispersion of $88\,\mathrm{km\,s^{-1}}$ and a redward offset of 1.5 times the halo circular velocity.

In \thesan, the simulated stellar populations and dust attenuation determine the UV luminosities. The calculation of intrinsic Ly$\alpha$ luminosities includes recombination and collisional excitation and accounts for stellar ionizing photons absorbed below the resolution scale \citep{SmithTHESANLyA2022}. \citet{Neyer2026} relate Ly$\alpha$ escape through dust to UV attenuation and adopt asymmetric, double-peaked profiles with widths and offsets that depend on halo circular velocity. They calibrate the model against Ly$\alpha$ luminosity functions at $z=5.7$ and 6.6. They evaluate transmission from the virial radius through the native mesh in 768 directions and assign satellite galaxies the transmission curves of their central galaxies. The two simulations can therefore associate the selected galaxies with different ionization environments even when we apply the same luminosity cuts. The volume-averaged neutral hydrogen fractions of the Extremely Early, Early, and Fiducial models at $z=7.14$ are approximately $0.23$, $0.37$, and $0.66$, respectively, while that of THESAN-1 at $z=7.0273$ is $0.42$ \citep{Kannan2022}.

\begin{figure*}[htbp]
\centering
\begin{minipage}[c]{0.97\linewidth}
% Split the vector panels at their gutters to keep neighbouring axis labels apart.
\begin{minipage}{\linewidth}
\centering
\makebox[0.042\linewidth][c]{\rotatebox[origin=c]{90}{\small\bfseries Deep}}%
\raisebox{-.48\height}{\includegraphics[width=.249\linewidth,trim={9bp 4bp 352.56bp 10bp},clip]{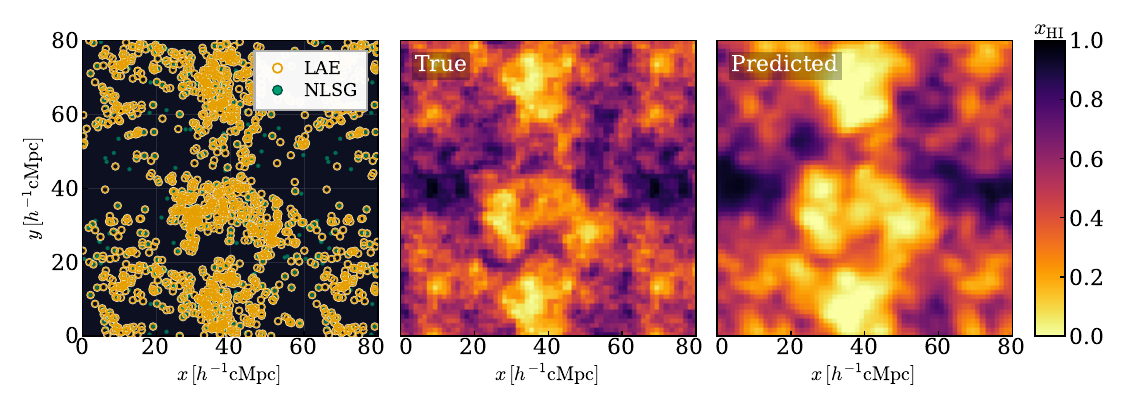}}\hfill
\raisebox{-.48\height}{\includegraphics[width=.208\linewidth,trim={190bp 4bp 200.06bp 10bp},clip]{Plots_THESAN/THESAN_L41_5_M18.pdf}}\hfill
\raisebox{-.48\height}{\includegraphics[width=.265\linewidth,trim={342bp 4bp 7.56bp 10bp},clip]{Plots_THESAN/THESAN_L41_5_M18.pdf}}\hfill
\raisebox{-.48\height}{\includegraphics[width=.234\linewidth,trim={19.5bp 20bp 25bp 20bp},clip]{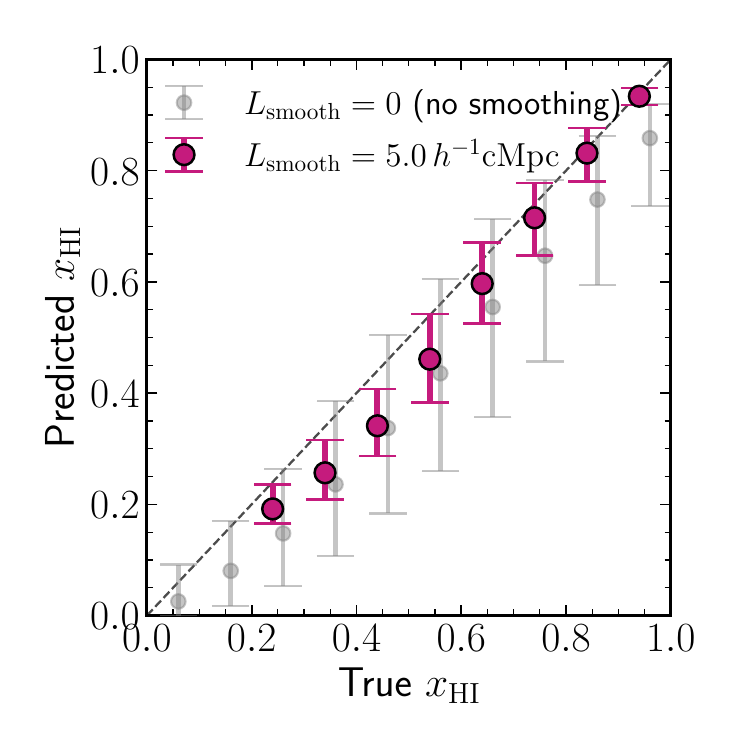}}%
\end{minipage}\par
\begin{minipage}{\linewidth}
\centering
\makebox[0.042\linewidth][c]{\rotatebox[origin=c]{90}{\small\bfseries Shallow}}%
\raisebox{-.48\height}{\includegraphics[width=.249\linewidth,trim={9bp 4bp 352.56bp 10bp},clip]{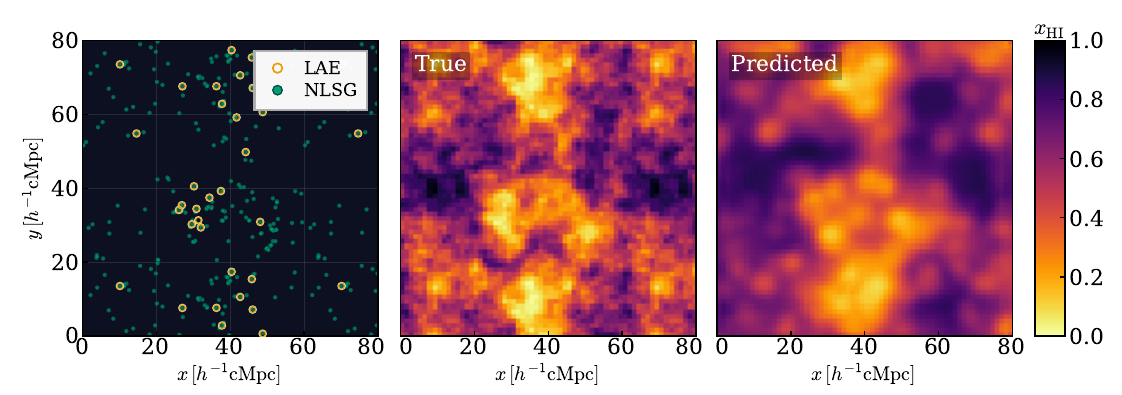}}\hfill
\raisebox{-.48\height}{\includegraphics[width=.208\linewidth,trim={190bp 4bp 200.06bp 10bp},clip]{Plots_THESAN/THESAN_L42_5_M19.pdf}}\hfill
\raisebox{-.48\height}{\includegraphics[width=.265\linewidth,trim={342bp 4bp 7.56bp 10bp},clip]{Plots_THESAN/THESAN_L42_5_M19.pdf}}\hfill
\raisebox{-.48\height}{\includegraphics[width=.234\linewidth,trim={19.5bp 20bp 25bp 20bp},clip]{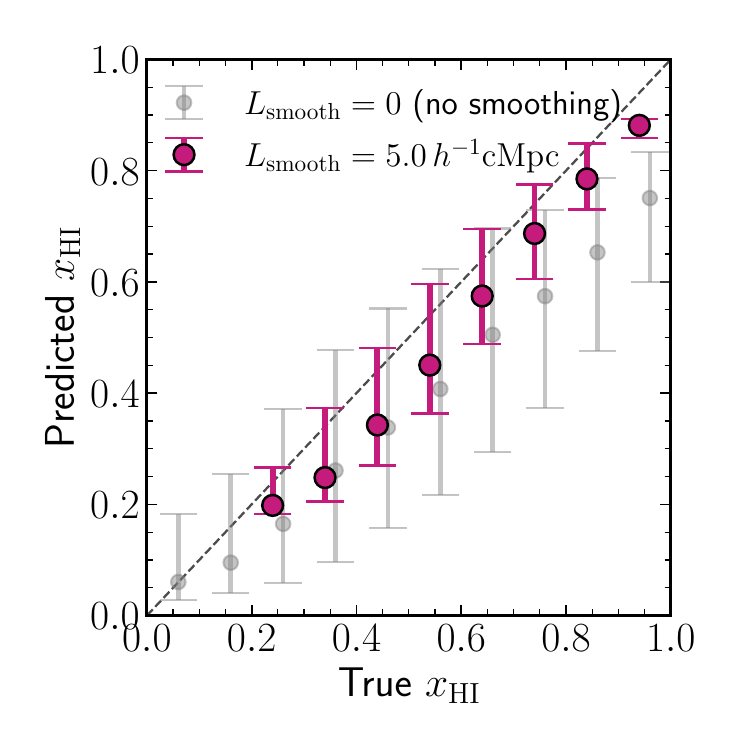}}%
\end{minipage}\par
\begin{minipage}{\linewidth}
\centering
\makebox[0.042\linewidth][c]{\rotatebox[origin=c]{90}{\small\bfseries LAE-only}}%
\raisebox{-.48\height}{\includegraphics[width=.249\linewidth,trim={9bp 4bp 352.56bp 10bp},clip]{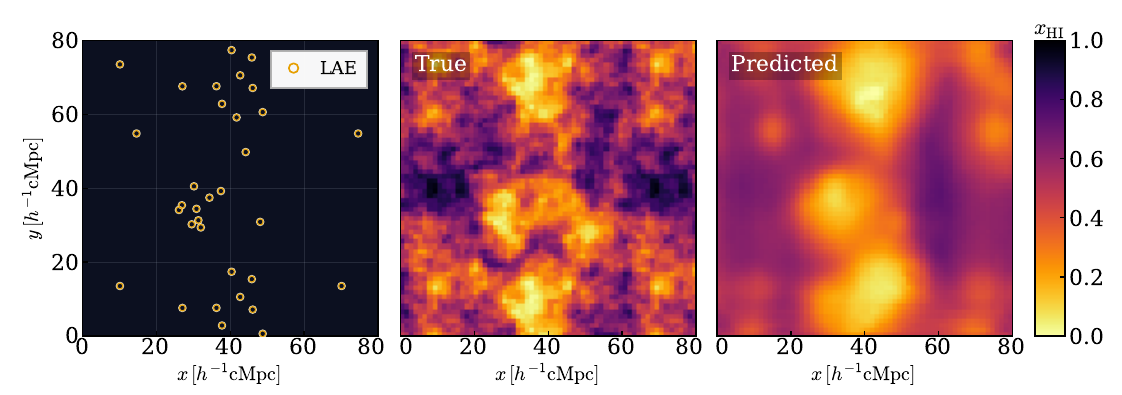}}\hfill
\raisebox{-.48\height}{\includegraphics[width=.208\linewidth,trim={190bp 4bp 200.06bp 10bp},clip]{Plots_THESAN/THESAN_L42_5.pdf}}\hfill
\raisebox{-.48\height}{\includegraphics[width=.265\linewidth,trim={342bp 4bp 7.56bp 10bp},clip]{Plots_THESAN/THESAN_L42_5.pdf}}\hfill
\raisebox{-.48\height}{\includegraphics[width=.234\linewidth,trim={19.5bp 20bp 25bp 20bp},clip]{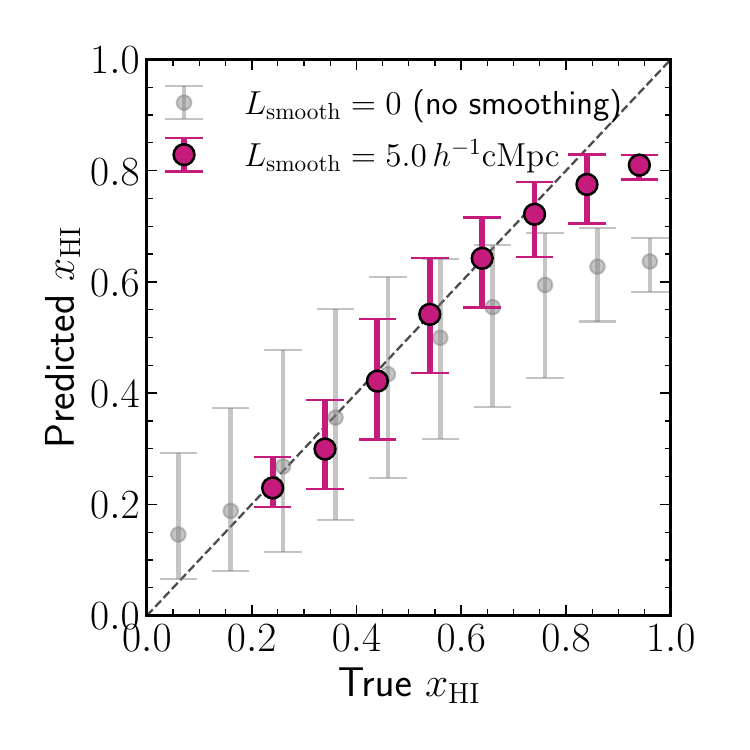}}%
\end{minipage}\par
\end{minipage}\par
\caption{Comparison of the true and reconstructed neutral hydrogen
fraction fields ($x_{\mathrm{HI}}$) in a representative region of
\textsc{thesan-1}, projected along the line of sight over
$30~h^{-1}\,\mathrm{cMpc}$.
Each row corresponds to a different survey configuration: Deep,
Shallow, and LAE-only (see Table~2).
The left three panels show the spatial distribution of LAEs
(orange circles) and non-Ly$\alpha$-selected galaxies (NLSGs, green dots), the true neutral fraction
map, and the reconstructed map.
The maps are shown without smoothing, with yellow and dark purple
denoting ionized and neutral gas, respectively.
The $80~h^{-1}\,\mathrm{cMpc}$ transverse window includes
$15.31~h^{-1}\,\mathrm{cMpc}$ of periodic repetition along each axis.
The rightmost panels show the median and 16th--84th percentiles
of predicted $x_{\mathrm{HI}}$ at fixed true $x_{\mathrm{HI}}$,
using projected pixels from all samples for both the unsmoothed
($L_{\mathrm{smooth}}=0$; grey) and smoothed
($L_{\mathrm{smooth}}=5~h^{-1}\,\mathrm{cMpc}$; magenta) fields.
The dashed line denotes the one-to-one relation.}
\label{fig:maps}
\end{figure*}

\subsection{Construction of the test sample}

We retain the three survey selections from Paper~I (Table~\ref{tab:cuts}). We use the 9651 galaxies in snapshot 054 of the \citet{Neyer2026} catalogue ($z=7.0232$) and the $512^3$ Cartesian ionization field from output 238 ($z=7.0273$) \citep{GaraldiTHESAN2024}. We use the same Ly$\alpha$ transmission direction for all galaxies, close to the negative line-of-sight axis (HEALPix RING index 764). Before applying the selection cuts, we perturb the observed Ly$\alpha$ and UV luminosities independently with Gaussian scatter of 0.1 dex.

The UV selection is independent of \emph{observed} Ly$\alpha$ luminosity, so some galaxies can enter both the UV and LAE samples. The parent \thesan\ catalogue imposes an \emph{intrinsic} Ly$\alpha$ luminosity threshold of $10^{41.5}\,\mathrm{erg\,s^{-1}}$. This threshold, which is absent from the Sherwood--Relics UV sample, can exclude galaxies that would enter a purely continuum-selected sample.

\begin{table}[htbp]
\centering
\caption{Survey selections and mean three-dimensional Pearson correlations in \thesan. The selection cuts are $\ell_\alpha>\ell_{\alpha,\mathrm{cut}}$ and $M_{\rm UV}<M_{\rm UV,cut}$, where $\ell_\alpha=\log_{10}[L_{\mathrm{Ly}\alpha}/(\mathrm{erg\,s^{-1}})]$. Subscripts on $r$ give the Gaussian smoothing length in $\mpc$. The Shallow and LAE-only samples use the same LAE cut.}
\label{tab:cuts}
\begin{tabular*}{.92\linewidth}{@{\extracolsep{\fill}}lccccc@{}}
\toprule
Sample & $\ell_{\alpha,\mathrm{cut}}$ & $M_{\rm UV,cut}$ & $r_0$ & $r_5$ & $r_{10}$\\
\midrule
Deep     & 41.5 & $-18$ & 0.78 & 0.92 & 0.95\\
Shallow  & 42.5 & $-19$ & 0.70 & 0.87 & 0.92\\
LAE-only & 42.5 & ---   & 0.58 & 0.76 & 0.82\\
\bottomrule
\end{tabular*}
\end{table}

\subsection{Cross-simulation inference with \torrch}

For each survey selection, we apply the corresponding three-dimensional U-Net trained exclusively on Sherwood--Relics in Paper~I. We use the same network weights and input normalisation as in Paper~I and use the \thesan\ ionization field only to evaluate the reconstructions. The encoder--decoder architecture uses skip connections to combine galaxy information across spatial scales and predicts the mean and variance of $\xhi$ in each voxel. We analyse the predicted mean because the predicted variance has yet to be calibrated as an uncertainty estimate.

We construct the input channels as in Paper~I. In each voxel, the LAE channel sums $\ell_\alpha-\ell_{\alpha,\mathrm{cut}}$ over LAEs. For the joint selections, a separate channel sums $M_{\rm UV,cut}-M_{\rm UV}$ over UV-selected galaxies. We shift galaxy positions along the line of sight by $v_\parallel/[aH(z)]$, where $v_\parallel$ is the physical peculiar velocity along the line of sight, $a$ is the scale factor and $H(z)$ is evaluated for $\Omega_{\rm m}=0.3089$ and $\Omega_\Lambda=0.6911$. The target ionization field remains in real space.

To retain the physical scales used in training, we keep the input dimensions at $64\times64\times24$ voxels and the voxel size at $1.25\,\mpc$. The $80\,\mpc$ transverse window extends beyond the \thesan\ box length of $64.69\,\mpc$. We therefore extend the galaxy and ionization fields periodically without rescaling them. Each periodic image of a galaxy inherits the luminosity perturbations of the original. In each output voxel, we average the Cartesian grid's ionized fractions, weighting each grid cell by its volume of overlap with the voxel, and subtract the result from unity. The original cell fractions are mass-weighted, so the resulting neutral fraction differs from a direct volume average over the gas.

We extract 21 overlapping slabs of depth $30\,\mpc$, with successive slabs offset by two voxels along the line of sight. The overlapping slabs allow us to assess the reconstruction performance across different placements of the survey window within the simulation volume. Transverse reflections give four orientations per slab, for a total of 84 samples. These samples all probe the same cosmological realisation, and one fundamental domain covers $(64.69/80)^2\simeq0.65$ of each slab's transverse area. The reported percentile ranges describe the spread across these correlated samples. They do not quantify uncertainty on the mean or cosmic variance.

\begin{figure*}[htbp]
\centering
\includegraphics[width=.528\linewidth,trim={15.5bp 16bp 13.5bp 8bp},clip]{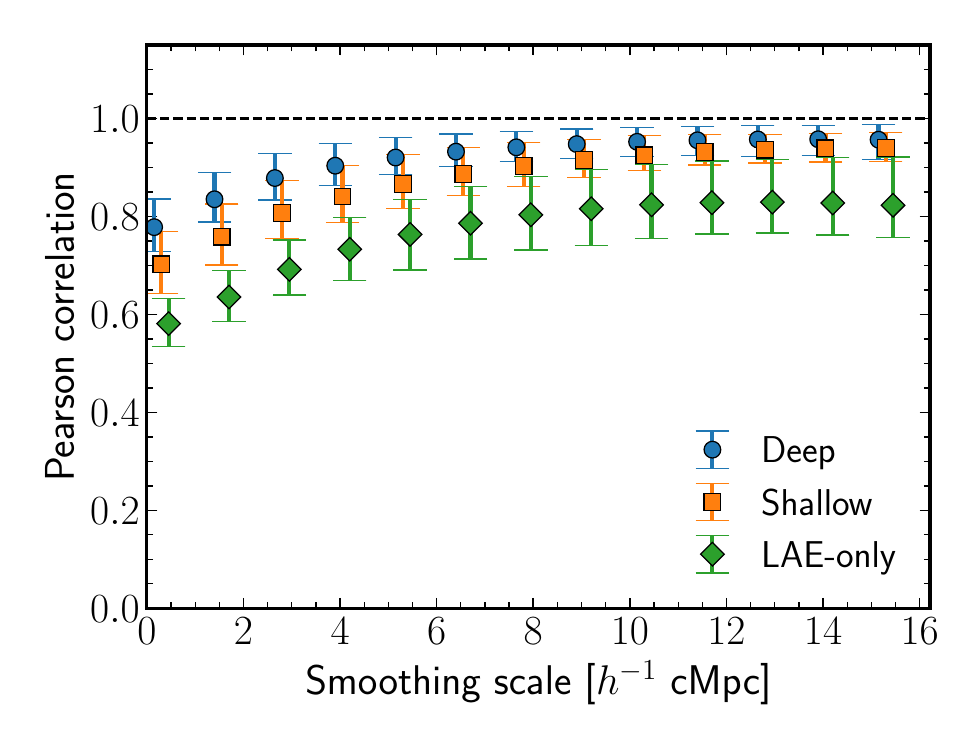}
\caption{Pearson correlation between the reconstructed and simulated three-dimensional neutral fraction fields in \thesan\ as a function of Gaussian smoothing length. Symbols denote the mean correlation over the 84 samples, evaluated before projection, and bars span the 16th--84th percentiles. The dashed line marks the maximum Pearson correlation of 1. The Shallow and LAE-only samples contain identical LAE populations.}
\label{fig:pearson}
\end{figure*}

\begin{figure*}[htbp]
\centering
\begin{minipage}[t]{.42\linewidth}
\centering
\includegraphics[width=\linewidth,trim={14bp 14bp 15bp 8bp},clip]{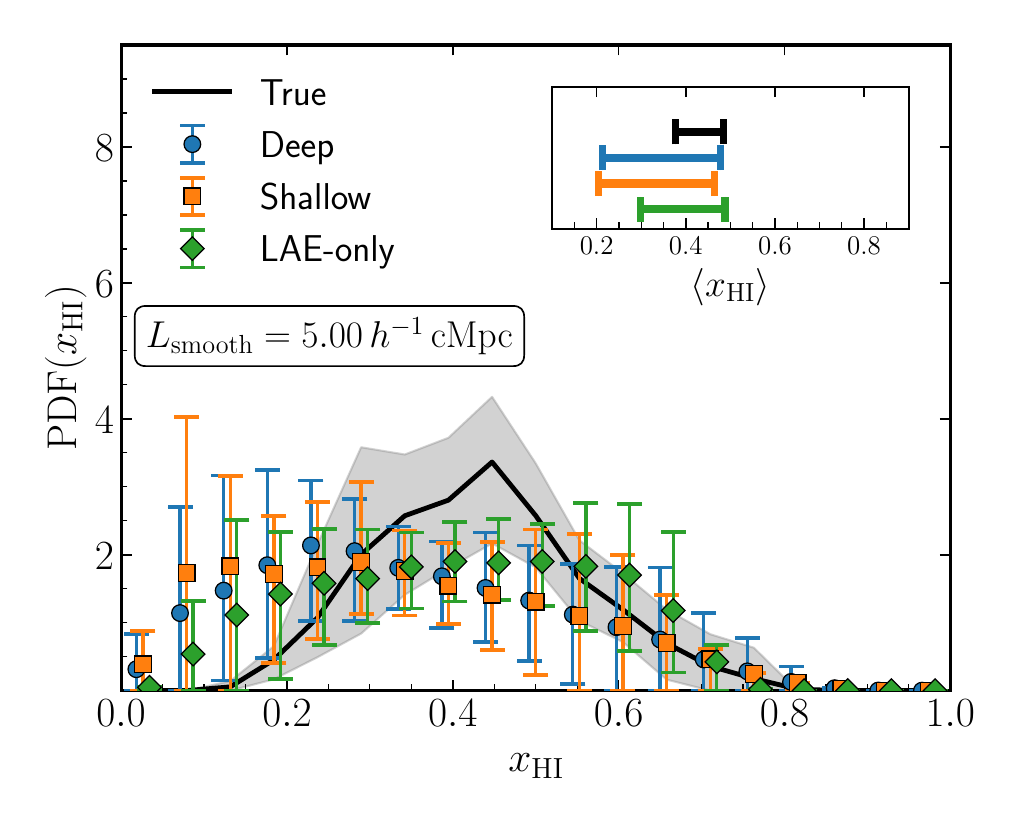}\par
\small (a) Probability density
\end{minipage}\hspace{.015\linewidth}%
\begin{minipage}[t]{.42\linewidth}
\centering
\includegraphics[width=\linewidth,trim={15bp 14bp 14bp 8bp},clip]{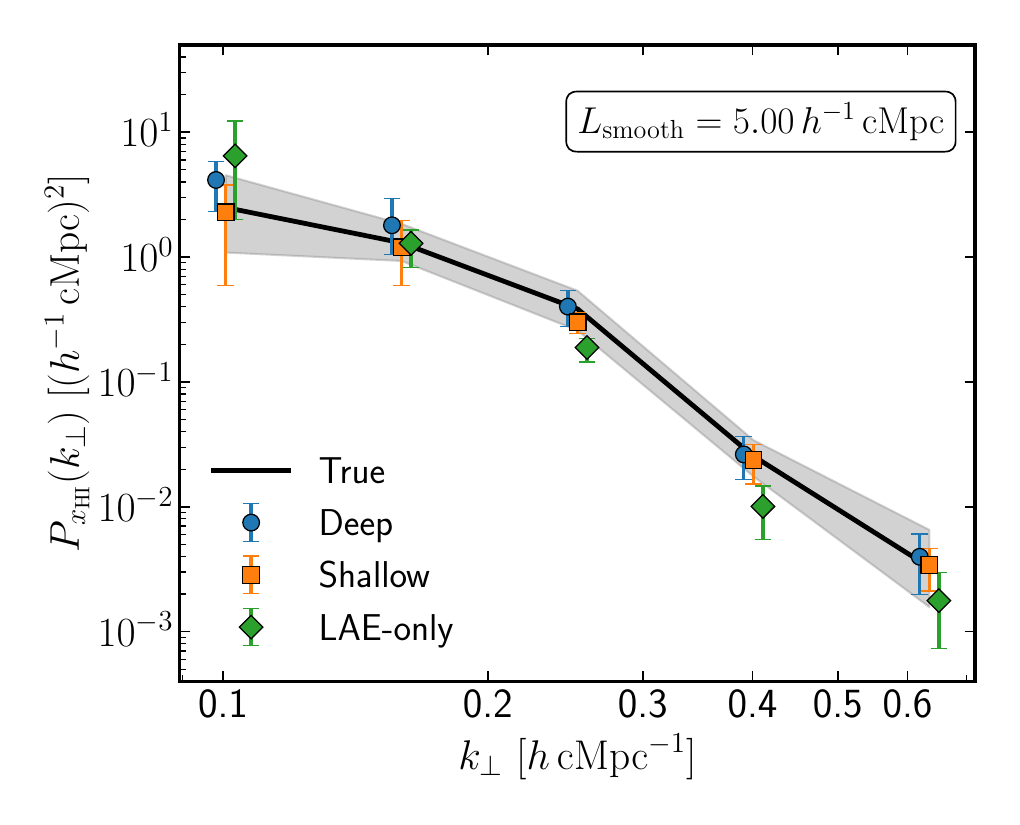}\par
\small (b) Transverse power spectrum
\end{minipage}\par
\caption{Statistics of the projected neutral fraction in \thesan, obtained by smoothing the three-dimensional fields with a $5\,\mpc$ Gaussian before averaging along the line of sight. Black curves and coloured symbols denote the mean statistics of the simulated and reconstructed fields, respectively. Shading and error bars span the 16th--84th percentiles across the correlated samples. The inset in (a) shows the central 68 per cent range of the mean neutral fractions of individual slabs.}
\label{fig:stats}
\end{figure*}

\section{Neutral hydrogen maps in THESAN}
\label{sec:results}

\subsection{Cross-simulation generalisation}

Figure~\ref{fig:maps} shows the same \thesan\ volume reconstructed for the three survey selections using networks trained exclusively on Sherwood--Relics. All three networks recover the prominent ionized regions near the centre of the map, despite the differences in how the two simulations model reionization and its galaxy tracers. The Shallow and LAE-only maps show where the UV-selected galaxies make a difference. The ionized region near $(x,y)=(50,30)\,\mpc$ extends well beyond the main concentration of bright LAEs. The Shallow reconstruction follows this extension and distinguishes it from the neutral gas at larger $y$, a boundary that is poorly recovered with LAEs alone. The Deep reconstruction traces the boundaries of the ionized regions in greater detail, although some of the finer structure remains unresolved.

To assess whether the agreement seen in the projected maps extends to the three-dimensional fields, we compute the voxel-wise Pearson correlation coefficient $r$ between the reconstructed and simulated $\xhi$ fields after smoothing both with an isotropic Gaussian of width $L_{\rm smooth}$. We evaluate $r$ in each slab before projection and average the coefficients over the samples. At the native resolution, $r=0.78$, 0.70 and 0.58 for the Deep, Shallow and LAE-only selections, respectively (Table~\ref{tab:cuts}). The correlations increase most rapidly over the first few $\mpc$ of smoothing (Fig.~\ref{fig:pearson}), consistent with the clearer recovery of extended ionized regions than of the finer structure within and around them.

The reconstruction fidelity in \thesan\ is comparable to that obtained within Sherwood--Relics for all three survey selections. At $L_{\rm smooth}=5\,\mpc$, the Deep reconstruction reaches $r=0.92$ in \thesan, compared with $r\simeq0.95$ in the held-out Sherwood--Relics octant. The corresponding Shallow values are 0.87 and approximately 0.85. For LAEs alone, $r=0.76$ in \thesan, at the upper end of the Sherwood--Relics range of 0.62--0.76. The simulations also differ in volume and reionization stage, so the small differences in $r$ cannot be assigned to individual astrophysical prescriptions. What the comparison establishes is that the correspondence between galaxy tracers and ionization structure learned in Sherwood--Relics remains predictive in an independent density realisation, despite simultaneous changes in the modelling of galaxies, Ly$\alpha$ emission and reionization.

The benefit of including UV-selected galaxies also carries over to \thesan. Shallow and LAE-only use the same LAE population, so the difference between their reconstructions shows what is gained by adding the continuum-selected sample. At $L_{\rm smooth}=5\,\mpc$, their correlations are 0.87 and 0.76, respectively, increasing to 0.92 and 0.82 at $10\,\mpc$. The improvement seen around the ionized region in Fig.~\ref{fig:maps} thus has a counterpart in the three-dimensional statistics. It also has a direct implication for survey design: UV-selected galaxies can help trace the extent of ionized regions where bright LAEs sample them sparsely.

\subsection{Recovery of neutral fraction statistics}

Pearson correlation is insensitive to additive offsets and positive rescaling, so we also examine the reconstructed neutral fraction statistics.
All three reconstructions tend to underestimate $\xhi$ along more neutral sightlines, and the LAE-only reconstruction overestimates it along highly ionized sightlines. Smoothing reduces the scatter, though offsets persist (Fig.~\ref{fig:maps}, right-hand panels).

The one-point PDFs broadly reproduce the simulated distribution, although both joint reconstructions assign somewhat greater probability to low neutral fractions (Fig.~\ref{fig:stats}a). Mean neutral fractions in individual reconstructed slabs are consistent with the simulated values within the reported sample-to-sample percentile ranges.

We compute the projected power spectrum by averaging the squared Fourier amplitudes in annuli of transverse wavenumber $k_\perp$. Both joint reconstructions broadly recover the amplitude and scale dependence of the simulated spectrum (Fig.~\ref{fig:stats}b), showing that they also reproduce the strength of transverse fluctuations across the scales probed. The LAE-only reconstruction has excess power in the lowest bin and a deficit on smaller scales. The lowest bin lies near the fundamental mode of the native simulation volume, $2\pi/(64.69\,\mpc)\simeq0.097\,h\,\mathrm{cMpc}^{-1}$, and is sampled by few independent modes. Periodically extending the volume repeats existing structure and adds no independent information on these scales.

Across the two simulations, \torrch\ broadly recovers both the spatial morphology and the statistical properties of the neutral fraction field without retraining or recalibration.

\section{Prospects for observational tomography}

The recovery of individual ionized regions in an independent simulation supports applying \torrch\ to existing galaxy surveys to infer where those regions lie. Fields with similar power spectra and bubble size distributions can differ substantially in their spatial morphology. The high voxel-wise correlations in Fig.~\ref{fig:pearson} show that the mapping learnt in Sherwood--Relics retains information about the locations of ionized regions in \thesan, despite differences in astrophysical modelling.

Two complementary effects may explain why the spatial reconstruction transfers across simulations. Regions of high galaxy density are generally associated with enhanced ionizing emissivity, while galaxies embedded in large ionized regions tend to exhibit higher Ly$\alpha$ transmission through the IGM. UV-selected galaxies thus trace the spatial distribution of potential ionizing sources, while the observed distribution of LAEs is additionally sensitive to the ionization structure of the IGM.

The improvement from adding UV-selected galaxies in both simulations has a practical implication for survey design. At the same LAE luminosity threshold, adding UV-selected galaxies raises $r$ by 0.11 at $5\,\mpc$. Extending both selections to the Deep limits raises it by a further 0.05. The Shallow reconstruction at $5\,\mpc$ also has a higher correlation than the LAE-only reconstruction at $10\,\mpc$ ($r=0.87$ and 0.82, respectively). These results favour combining wide-field LAE surveys with deep continuum-selected samples that have sufficiently precise redshifts.

COSMOS provides a field in which to make and test such a map. Subaru has already mapped the LAE distribution there \citep{ouchi2018,Yoshioka2022}. The Subaru Prime Focus Spectrograph programme \href{https://subarutelescope.org/Proposals/Pastinfo/s26a.html}{S26A-131} (PI K.~Kakiichi) targets Ly$\alpha$ within the footprint of the JWST COSMOS-3D slitless survey \citep{Kakiichi2024}, and the JWST/NIRSpec programme LIGHT (GO~11371) will provide complementary spectroscopy \citep{Meyer2026}. One test is to ask whether galaxies held out of the reconstruction show stronger Ly$\alpha$ visibility inside the inferred ionized regions, at fixed redshift, UV luminosity and local galaxy density.

The Nancy Grace Roman Space Telescope will extend this approach to larger contiguous volumes. Roman Cycle~1 programme 19053 \citep{Jin2026} will combine Lyman-break galaxies and grism-selected LAEs at $z\simeq7$--8 in the deep tier of the High-Latitude Wide-Area Survey. After calibration against different ionizing source prescriptions, neutral fraction profiles around bright and faint galaxies could constrain how ionizing emissivity varies with galaxy luminosity and, indirectly, how the ionizing escape fraction depends on halo mass. The reconstructed fields would also provide spatial templates for cross-correlation with redshifted 21-cm observations \citep{Yoshiura2021}.

\section{Conclusions}

We tested how sensitive galaxy-based reionization tomography is to the astrophysical assumptions of the training simulation by applying \torrch\ networks trained on Sherwood--Relics to \thesan\ without retraining or recalibration. Despite substantial differences in how the two simulations model reionization and its galaxy tracers, the Deep reconstruction (LAEs with $L_{\mathrm{Ly}\alpha}>10^{41.5}\,\mathrm{erg\,s^{-1}}$ and UV-selected galaxies with $M_{\mathrm{UV}}<-18$) achieves a voxel-wise Pearson correlation of 0.78 at native reconstruction resolution and 0.92 after smoothing on $5\,\mpc$ scales, close to 0.95 in Sherwood--Relics at the same scale. At the shallower LAE cut of $L_{\mathrm{Ly}\alpha}>10^{42.5}\,\mathrm{erg\,s^{-1}}$, adding UV-selected galaxies with $M_{\mathrm{UV}}<-19$ raises the correlation in \thesan\ from 0.76 to 0.87 at $5\,\mpc$, showing that their contribution carries over to the independent simulation.

The recovery of both the spatial distribution and statistical properties of the neutral hydrogen field across two substantially different simulation frameworks suggests that the relationship between observable galaxy populations and reionization morphology is robust to the astrophysical prescriptions explored here. These results provide a basis for applying \torrch\ to existing and forthcoming galaxy surveys to map the patchy distribution of neutral hydrogen ahead of direct 21-cm imaging.

\begin{acknowledgements}[Acknowledgements]
This work is supported by the Department of Atomic Energy, Government of India, under Project Identification Numbers RTI-4012 and RTI-4013.
MV is supported by the INFN PD51 INDARK grant and by the INAF Theory Grant ``Cosmological investigation of the cosmic web''.  MV is partially supported by the Fondazione ICSC, Spoke 3 ``Astrophysics and Cosmos Observations'', Piano Nazionale di Ripresa e Resilienza Project ID CN00000013 ``Italian Research Center on High-Performance Computing, Big Data and Quantum Computing'' funded by MUR Missione 4 Componente 2 Investimento 1.4: Potenziamento strutture di ricerca e creazione di ``campioni nazionali di R\&S (M4C2-19)'' - Next Generation EU (NGEU).
This work was performed partially using the DiRAC Data Intensive service CSD3 at the University of Cambridge, managed by the University of Cambridge University Information Services on behalf of the STFC DiRAC HPC Facility, and the DiRAC Extreme Scaling service Tursa at the University of Edinburgh, managed by the Edinburgh Parallel Computing Centre on behalf of the STFC DiRAC HPC Facility (www.dirac.ac.uk). The DiRAC components of CSD3 at Cambridge and Tursa at Edinburgh were funded by BEIS, UKRI and STFC capital funding and STFC operations grants. DiRAC is part of the UKRI Digital Research Infrastructure. The project was also supported by a Swiss National Supercomputing Centre (CSCS) grant under project ID s1114. The authors acknowledge the computational resources provided by the Department of Theoretical Physics, Tata Institute of Fundamental Research (TIFR).
The work has been performed as part of the DAE-STFC collaboration `Building Indo-UK collaborations towards the Square Kilometre Array' (STFC grant reference ST/Y004191/1). JSB acknowledges support by STFC consolidated grant ST/X000982/1. LK acknowledges the support of a Royal Society University Research Fellowship (grant number URF$\backslash$R1$\backslash$251793). GK also gratefully acknowledges the KICC Medium-Term Visitor programme.
This research used resources of the Oak Ridge Leadership Computing Facility at the Oak Ridge National Laboratory, which is supported by the Office of Science of the U.S. Department of Energy under Contract No. DE-AC05-00OR22725. These resources were granted via INCITE AST206. We also acknowledge the use of OpenAI's ChatGPT for support with code implementation, text refinement, and certain analytical calculations.
\end{acknowledgements}

\section*{Data availability}
The \href{https://www.thesan-project.com/thesan/data.html}{\textsc{thesan} data release} and the \href{https://www.thesan-project.com/thesan/Lya_catalogs.html}{Ly$\alpha$ catalogues} provide the test data \citep{GaraldiTHESAN2024,Neyer2026}. The training catalogue generator is available as \href{https://github.com/soumak-maitra/SiMPLE-Gen}{\textsc{SiMPLE-Gen}}. The remaining data and code are available from the corresponding author on reasonable request.

\bibliographystyle{aasjournalv7.1}
\bibliography{thesan_letter}
\end{document}